\documentclass[twocolumn,
amsmath,amssymb,aps,
 prc,
 superscriptaddress,
 nofootinbib]{revtex4-2}
\usepackage{amsmath,amssymb,amsfonts}
\usepackage{graphicx}
\usepackage[table]{xcolor}
\usepackage{textcomp}
\usepackage{hyperref}
\usepackage{multirow}
\usepackage{dirtytalk}
\usepackage{booktabs}
\newcommand{\iso}[2]{$^{#1}$#2}
\newcommand{\cevns}[0]{CE$\nu$NS}
\newcommand{\reaction}[0]{\iso{72}{Ge}(n,$\gamma$)\iso{73}{Ge}}
\begin{document}
\title{Experimental Reevaluation of the 68.75~keV $\gamma$-Ray Energy in \iso{73}{Ge} \linebreak and Recommended Nuclear Data Value}
\author{Ethan Todd}
\affiliation{Department of Physics, University of Michigan, Ann Arbor, MI, USA}
\author{Valentin Fondement}
\affiliation{Department of Nuclear Engineering and Radiological Sciences, University of Michigan,  Ann Arbor, MI, USA}
\author{Alexander Kavner}
\affiliation{Physik-Institut, University of Z\"urich, Z\"urich, Switzerland}
\author{Igor Jovanovic}
\affiliation{Department of Nuclear Engineering, University of California, Berkeley,  Berkeley, CA, USA}
\begin{abstract}
	Understanding the response of radiation detectors to nuclear recoils is crucial for coherent elastic neutrino-nucleus scattering measurements and dark matter direct detection experiments.
	Recent measurements of the response of high-purity germanium to 255~eV$_\mathrm{nr}$ nuclear recoils suggest a substantially higher-than-expected ionization yield in this low-energy regime.
	However, these results are directly dependent on a decades-old nuclear data value for the $\gamma$ ray corresponding to the \iso{73}{Ge} $7/2^+ \rightarrow 9/2^+$ transition.
	We remeasure the $\sim$68.75~keV $\gamma$ ray with a modern CdZnTe detector to avoid systematic effects that may have affected past reported measurements.
	We find a value of $68.7523 \pm 0.0144$~keV and ultimately recommend a value of $68.7544 \pm 0.0037$~keV for future nuclear data evaluations.
	The result suggests that the higher-than-expected sensitivity of germanium to low-energy recoils may be genuine and motivates future systematic studies of detector sensitivity to neutrinos and WIMP dark matter.
\end{abstract}
\maketitle
\section{Introduction}
\label{sec:introduction}
\par Characterization of detector response to nuclear recoils is critical for detecting neutrinos via coherent elastic neutrino-nucleus scattering (\cevns)~\cite{Freedman1974,Akimov2017,Colaresi2022,Ackermann2024,Ackermann2025,Xu2023} and for direct detection of dark matter~\cite{Lewin1996,MarrodanUndagoitia2016,Xu2023}.
High-purity germanium (HPGe) detectors have emerged as popular candidates for detecting these interactions because of their low energy thresholds~\cite{Barbeau2007,Soma2016,Bonet2021,Adamski2025}.
In HPGe, the quantity of interest is the quenching factor $Q$, defined as the ratio of the ionization produced by a nuclear recoil to that produced by an electron recoil of the same energy.
The quenching factor in germanium is well understood at energies above $\sim$10~keV$_\mathrm{nr}$.
In contrast, both quenching factor measurements under 10~keV$_\mathrm{nr}$~\cite{Collar2021, Bonhomme2022,Collar2022,Kavner2024} and their use in interpreting reactor \cevns{} experiments~\cite{Colaresi2022,Ackermann2024,Ackermann2025} are inconsistent.
\par Determining the quenching factor requires producing nuclear recoils of known energy, which is challenging at low energies.
The most recent sub-keV$_\mathrm{nr}$ quenching factor measurements in germanium rely on thermal neutron capture followed by emission of a high-energy $\gamma$ ray, which constrains the nuclear recoil energy due to conservation of momentum.\footnote{This technique has recently been termed CRAB (calibrated recoils for accurate bolometry), especially when applied to cryogenic detectors~\cite{Thulliez2021,Wagner2022}.}
\begin{figure}[tbp]
	\centering
	\includegraphics{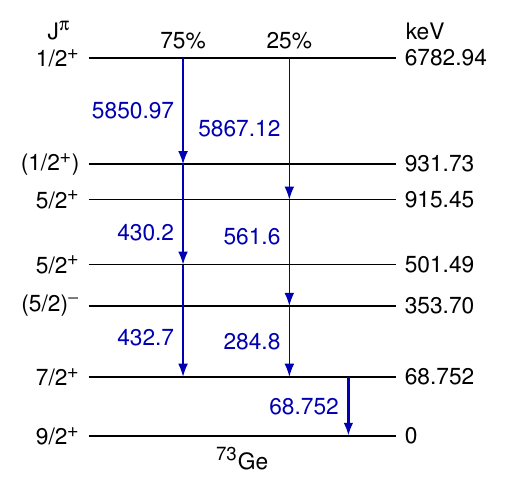}
	\caption{The $\gamma$-ray cascade of \iso{73}{Ge} that feeds the 68.75~keV level following thermal neutron capture on \iso{72}{Ge}, with the evaluated levels, spin-parities ($J^\pi$), and $\gamma$-ray energies according to Ref.~\cite{Singh2019} (not to scale). The percentages shown above the top level are the relative intensities of the two paths normalized to the combined intensity of their primary $\gamma$ rays.}
	\label{fig:decay_cascade}
\end{figure}
The \reaction{} reaction populates the $J^\pi = 1/2^+$, 6782.94~keV level of \iso{73}{Ge}, which can decay to the ground state \textit{via} the $\gamma$-ray cascade depicted in Fig.~\ref{fig:decay_cascade}.
The initial decay of the cascade produces an intensity-weighted recoil energy of 252.3~eV$_\mathrm{nr}$ from its $\sim$5.9~MeV $\gamma$ rays~\cite{Singh2019}; the subsequent $\gamma$ rays, emitted from the nucleus at rest, each add a recoil of 2.3~eV$_\mathrm{nr}$ or less, for a total of 255.1~eV$_\mathrm{nr}$.\footnote{This differs slightly from the 254.1~eV$_\mathrm{nr}$ that Jones and Kraner derived from the values known in 1975~\cite{Jones1975}. Neither this difference nor the assumption that the subsequent recoils produce only phonons substantially affects the results of recent measurements.}
\par Previous measurements~\cite{Collar2021,Kavner2024} utilized this process to measure the germanium quenching factor at 255~eV$_\mathrm{nr}$,
and reported a quenching factor significantly higher than both historical measurements~\cite{Jones1975} and theoretical predictions~\cite{Lindhard1963,Kavner2024}.
The ionization from the recoil is measured in sum coincidence with the 68.75~keV $\gamma$ ray, so the quenching factor is computed as
\begin{equation}
	Q = \frac{E_\mathrm{sum} - E_\gamma}{E_{\mathrm{nr}}},
\end{equation}
where $E_\mathrm{sum}$ is the measured energy of the summed $\gamma$ ray and recoil, $E_\gamma$ is the energy of the 68.75~keV $\gamma$ ray, and $E_\mathrm{nr}$ is the 255.1~eV$_\mathrm{nr}$ recoil energy.
The extracted quenching factor is therefore systematically dependent on the known value of the 68.75~keV $\gamma$-ray energy.
Here, we remeasure this $\gamma$ ray with a CdZnTe (CZT) detector.
\section{Previous Measurements}
\label{sec:previous}
\par The adopted value for the 68.75~keV $\gamma$-ray energy in Nuclear Data Sheets is reported as $68.752 \pm 0.007$~keV~\cite{Singh2019} based on the measurements of 1971 by Jones and Kraner utilizing the \reaction, \iso{73}{Ge}(p,p$'\gamma$)\iso{73}{Ge}, and \iso{73}{Ge}($\alpha, \alpha'$)\iso{73}{Ge} reactions~\cite{Jones1971}.
These measurements were performed using both Si(Li) and Ge(Li) detectors that were calibrated using the \iso{241}{Am} 59.5~keV $\gamma$ ray and Pb K$\alpha$ X rays.
The same calibration method is used in the historical and modern quenching factor measurements~\cite{Jones1971,Jones1975,Collar2021,Kavner2024}.
Jones and Kraner report an additional measurement of $68.755 \pm 0.005$~keV acquired \textit{via} a Si(Li) detector as part of their 1975 quenching factor study, in agreement with their prior results~\cite{Jones1975}.
In contrast, Weishaupt and Rabenstein report this level to be $68.84 \pm 0.05$~keV~\cite{Weishaupt1972}.
This exceeds all of the known measurements of the combined $\gamma$ and recoil signal~\cite{Jones1975,Collar2021,Kavner2024}.
The lack of experimental details, other than the use of a Ge(Li) detector, suggests that the $\gamma$ signal of this result may have been contaminated by the recoil.
\par There are four recent measurements; the first comes from Collar \textit{et al.}~\cite{Collar2021}, who report $68.734 \pm 0.020$~keV, measured with HPGe.
Collar~\textit{et~al.}~\cite{Collar2021} detail an elaborate shielding arrangement and report a value substantially lower than the measurements of the combined $\gamma$ and recoil signal, but the possibility of neutrons reaching the detector and inducing ionization, which contributes to the 68.75~keV line, cannot be ruled out.
The measurement is excluded from further consideration on this basis.\footnote{The inclusion of the Collar~\textit{et al.} value (after the recalibration described in Sec.~\ref{sec:recommended}) would lower the recommended value by 0.6~eV and the uncertainty by 0.1~eV.}
Kavner \textit{et~al.} report three measurements of $68.7529 \pm 0.0114$~keV (silicon detector), $68.7484 \pm 0.0189$~keV (CdTe detector), and $68.7555 \pm 0.0128$~keV (silicon detector)~\cite{Kavner2026}.
Kavner \textit{et al.} also report a preliminary analysis of the measurement discussed here, which is superseded by the present analysis.
\par The existing measurements inform the requirements that new measurements must satisfy.
We follow the approach of Collar \textit{et al.}~\cite{Collar2021} and Kavner \textit{et al.}, and use a detector distinct from the irradiated germanium sample.
However, we require a detector that does not contain germanium, but has good energy resolution.
Additionally, we require that all measurements used to determine the recommended value meet this same requirement.
This rules out the measurements of Weishaupt and Rabenstein and Collar \textit{et al.}, as well as the measurements of Jones and Kraner that use Ge(Li) (or whose detector is not stated).
This also results in our recommended value differing from that of Kavner \textit{et al.}~\cite{Kavner2026}.
Finally, we utilize current values for the calibration lines~\cite{Deslattes2003,DDEP}.
Consequently, experiments that used out-of-date values~\cite{Bearden1967} must be recalibrated before inclusion in the recommended value.
\section{Experimental Details}
\label{sec:experiment}
We conducted an experimental campaign to measure the 68.75~keV $\gamma$ ray with a CZT detector at the Ohio State University Nuclear Reactor Laboratory.
The research reactor can produce a thermal neutron beam with a flux of 1--2$\times 10^6$ neutrons cm$^{-2}$ s$^{-1}$ when operated at full power~\cite{Turkoglu2012}.
The thermal neutron beam is well characterized; only 3.76 neutrons out of 1000 delivered to the experimental station have an energy above 0.4~eV~\cite{Turkoglu2012}.
We used an H3D M400 CZT detector for these measurements, which exhibits high efficiency, good energy resolution, and position sensitivity~\cite{Goodman2020,H3D}.\footnote{This work measured 3.5\% FWHM at 59.5~keV and 2.5\% FWHM at 81~keV using \iso{241}{Am} and \iso{133}{Ba} sources, respectively.}
However, the detector efficiency comes at a cost for this application; practical reactor powers were restricted to 25\% or lower in order to prevent the signal from being overwhelmed by the $\gamma$-ray background.
\par
\begin{figure}[tbp]
	\centering
	\includegraphics[width=0.75\columnwidth]{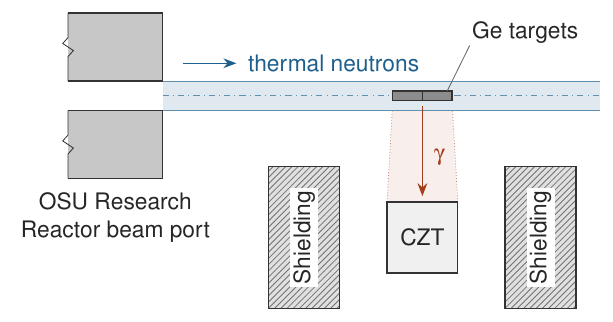}
	\caption{Schematic of the OSU measurement (not to scale). Thermal neutrons irradiate germanium targets, and the emitted $\gamma$ rays are detected by a CZT detector surrounded by shielding of various compositions.}
	\label{fig:czt_setup}
\end{figure}

We irradiated two germanium disks with natural isotopic abundance, each roughly 2.5~cm in diameter and 1~cm thick.
We placed the CZT detector as close to the samples as possible without entering the beamline, as shown in Fig.~\ref{fig:czt_setup}.
We collected data with multiple shielding configurations over the course of the experiment.
For each configuration and reactor power, we acquired data with (signal) and without (active background) the germanium samples present to confirm that the signal originated from activation of the germanium sample.
The results reported here were extracted from two days of data, denoted day~1 and day~2.
On day~1, a lead castle surrounded the detector on the two sides shown in Fig.~\ref{fig:czt_setup}, while cadmium and copper provided additional shielding.
We acquired data at 10\% and 25\% reactor power with the cadmium shield, and at 10\% with the copper shield.
On day~2, we removed the lead shielding.
Reactor power was limited to 5\% on day~2 due to reduced shielding.
The lack of shielding resulted in more neutrons interacting with the CZT detector, which helped quantify the escape peaks of the \iso{113}{Cd}(n,$\gamma$) 95.902~keV $\gamma$ ray as discussed in Section~\ref{sec:escapes}.
\section{Results}
\label{sec:results}
\subsection{Gain matching and event filtering}
\label{sec:filter}
\begin{figure}[tbp]
	\centering
	\includegraphics[width=0.75\columnwidth]{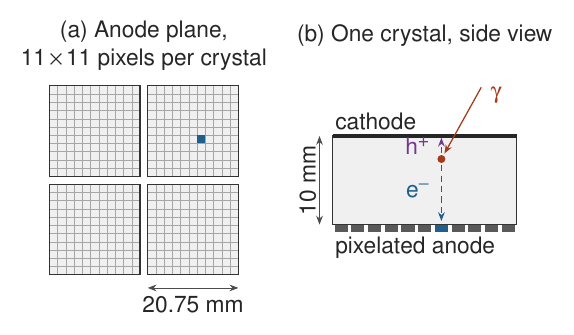}
	\caption{The H3D M400 CZT detector geometry as described by Ref.~\cite{H3D}, with each panel to scale: (a)~The $11 \times 11$ pixel anode array of the four $20.75 \times 20.75 \times 10$~mm crystals; (b)~Side view of a single crystal, in which the cathode faces a $\gamma$-ray source, and the energy deposition occurs near the cathode.}
	\label{fig:czt_geometry}
\end{figure}

Figure~\ref{fig:czt_geometry} shows the structure of the position-sensitive M400 detector.
Each recorded event may contain multiple energy depositions, each with a timestamp, position, and energy.
\par We performed coarse gain matching and pixel selection using the 558.456~keV $\gamma$ ray of \iso{113}{Cd}(n,$\gamma$)\iso{114}{Cd}, assuming that captures are uniformly distributed over the active volume.
Most pixels showed the expected 3.0~keV FWHM resolution and were already gain-matched at 558~keV; we discarded events from the 47 of 484 pixels with outlying gain or poor resolution.
The pixel-selection process used only interactions that deposit all their energy in a single pixel, so we enforced this requirement for the rest of the analysis to ensure consistency.
This cut removed $\sim$1\% of events in the 40--110~keV region that pass every other selection.
\par For the $<$100~keV events of interest, the high effective $Z$ of the detector crystal means that most interactions are photoelectric and appear in the detector output as a single event.
We selected only single-interaction events and discarded events that contained multiple interactions, such as Compton scattering followed by the photoelectric effect.
We collected data with the cathode side of the detector facing the germanium sample, so we accepted only events occurring within 2~mm of the cathode surface.
\par We finally conducted further gain matching in the region of interest using the Pb K$\alpha_1$ and the 95.902~keV $\gamma$ ray of \iso{113}{Cd}(n,$\gamma$) for data acquired on days~1 and~2, respectively.
We used only events passing the aforementioned filtering for matching.
The two-step gain-matching process improved the statistical agreement of the 68.75~keV measurements.
\subsection{Calibration and peak shapes}
\label{sec:calibration}
The available \iso{241}{Am} source was too weak for \textit{in situ} calibration during reactor operation, but the H3D M400 was relatively stable over the course of a single day.
For day~1, we formed a linear reference calibration, $E_0(\mathrm{ADC}) = a_0\cdot\mathrm{ADC}+ b_0$, using the Pb K$\alpha$ peaks of the Cu-shield active background run and the \iso{241}{Am} data acquired immediately afterward.
To account for drift or rate dependence of the gain, we recalibrated every other run $r$ on that day using its own Pb K$\alpha$ centroids $\mathrm{ADC}_{r,i}$.
The difference from the reference energies is calculated by the uncertainty-weighted mean residual
\begin{equation}
	\Delta_r = \frac{\sum_i w_{r,i}\,\bigl[E_0(\mathrm{ADC}_{r,i}) - E_i\bigr]}{\sum_i w_{r,i}},
	\label{eq:pbresid}
\end{equation}
where $E_i$ are the literature energies and $w_{r,i} = 1/\sigma_{r,i}^2$ are the inverse variances of the centroids.
The two Pb peaks are only 2.2~keV apart, which is too small an energy range to determine if the drift is constant or energy-dependent.
We thus evaluated both cases:
\begin{alignat}{2}
	E_r^{a} & = a_r\cdot\mathrm{ADC} + b_0, & \qquad a_r & = a_0 - \Delta_r/\overline{\mathrm{ADC}}_r, \label{eq:gain} \\
	E_r^{b} & = a_0\cdot\mathrm{ADC} + b_r, & \qquad b_r & = b_0 - \Delta_r, \label{eq:offset}
\end{alignat}
where $\overline{\mathrm{ADC}}_r$ is the weighted mean of the $\mathrm{ADC}_{r,i}$.
The midpoint of the Ge centroids obtained from the fit to the calibrated dataset of each case was taken as the nominal value, and half the difference between the centroids was taken as a systematic.
\par We removed the lead shielding on day~2, so we formed a linear calibration using data from \iso{241}{Am} and \iso{133}{Ba} sources acquired after the reactor was powered off.
We performed calibration after filtering and data gain matching to reduce possible pre-processing bias.
\par The H3D M400 detector reconstructs the depth of each interaction and uses depth information to correct the signal for position-dependent charge collection~\cite{He1999,Zhang2004}.
Nevertheless, at the 68.75~keV energy of interest, the peaks still contain low-energy tails originating from incomplete charge collection, which cannot be neglected.
We use a peak model based on Ref.~\cite{Boggs2023}, which consists of a Gaussian peak with an exponential low-side tail.\footnote{Ref.~\cite{Boggs2023} introduces this model to account for charge sharing between adjacent segments of a segmented germanium detector, but the observed effect is practically indistinguishable from the incomplete charge collection in CZT.}
We took the mean of the Gaussian component of the peak as the true peak position for calibration and measurement.
We modeled the Compton continuum as a constant term in the day~1 datasets, and as linear in the day~2 data.
\subsection{Escape peaks of the 95.902~keV $\gamma$ ray}
\label{sec:escapes}
The active background spectrum recorded on day~2 contained peaks near the $\gamma$ ray of interest that could not be attributed to Pb fluorescence.
Geant4~\cite{Agostinelli2003} simulations showed that these additional peaks were escape peaks originating from the 95.902~keV $\gamma$ ray produced by neutron capture on \iso{113}{Cd} in the detector.
The peaks, which arise from Cd or Te X-ray escape, are listed in Table~\ref{tab:escapes}.
We directly observed the peaks only in the day~2 data, but their presence in the day~1 data is expected given the presence of the 95.902~keV $\gamma$ ray.
The position distribution of the 95.902~keV line does not depend on the presence of the Cd shield, so shield captures contribute negligibly to the escape peaks.
We determined the expected intensity of the escape peaks relative to the 95.902~keV peak, with an uncertainty of 10\%, directly from the active background data for day~2 over the same 62--78~keV range as the day~2 Ge fit; a quadratic continuum was required in order to achieve a satisfactory fit over this range ($\chi^2/\mathrm{ndf} = 1.274$).
We determined the intensities of the escape peaks relative to each other from Geant4 simulations of captures in the CZT crystal.
We included the escape peaks in the fitting functions to the Ge $\gamma$ ray as fixed lines scaled to the measured yield of the 95.902~keV peak in the same dataset.
We included the effect of the uncertainty in the expected escape-peak yield on the measured Ge centroid as a systematic.
\begin{table}[tbp]
	\centering
	\caption{List of escape peaks of the 95.902~keV $\gamma$ ray from \iso{113}{Cd}(n,$\gamma$), accounting for the Cd and Te K X-ray energies~\cite{Deslattes2003}. The intensities are given relative to the 95.902~keV peak. The peaks within the K$\alpha$ and K$\beta$ series are summed in the table, but not in the fit.}
	\label{tab:escapes}
	\small
	\begin{tabular}{@{}lcc@{}}
		\toprule
		X ray        & \shortstack{Escape peak          \\\rule{0pt}{2.0ex}[keV]} & Intensity \\
		\midrule
		Cd K$\alpha$ & 72.73, 72.92            & 0.0551 \\
		Cd K$\beta$  & 69.26, 69.82            & 0.0150 \\
		Te K$\alpha$ & 68.43, 68.70            & 0.0029 \\
		Te K$\beta$  & 64.19, 64.92            & 0.0009 \\
		\bottomrule
	\end{tabular}
\end{table}
\subsection{Fitting the $\gamma$-ray peak}
\label{sec:measurement}
\begin{figure}[tbp]
	\centering
	\includegraphics[width=\columnwidth]{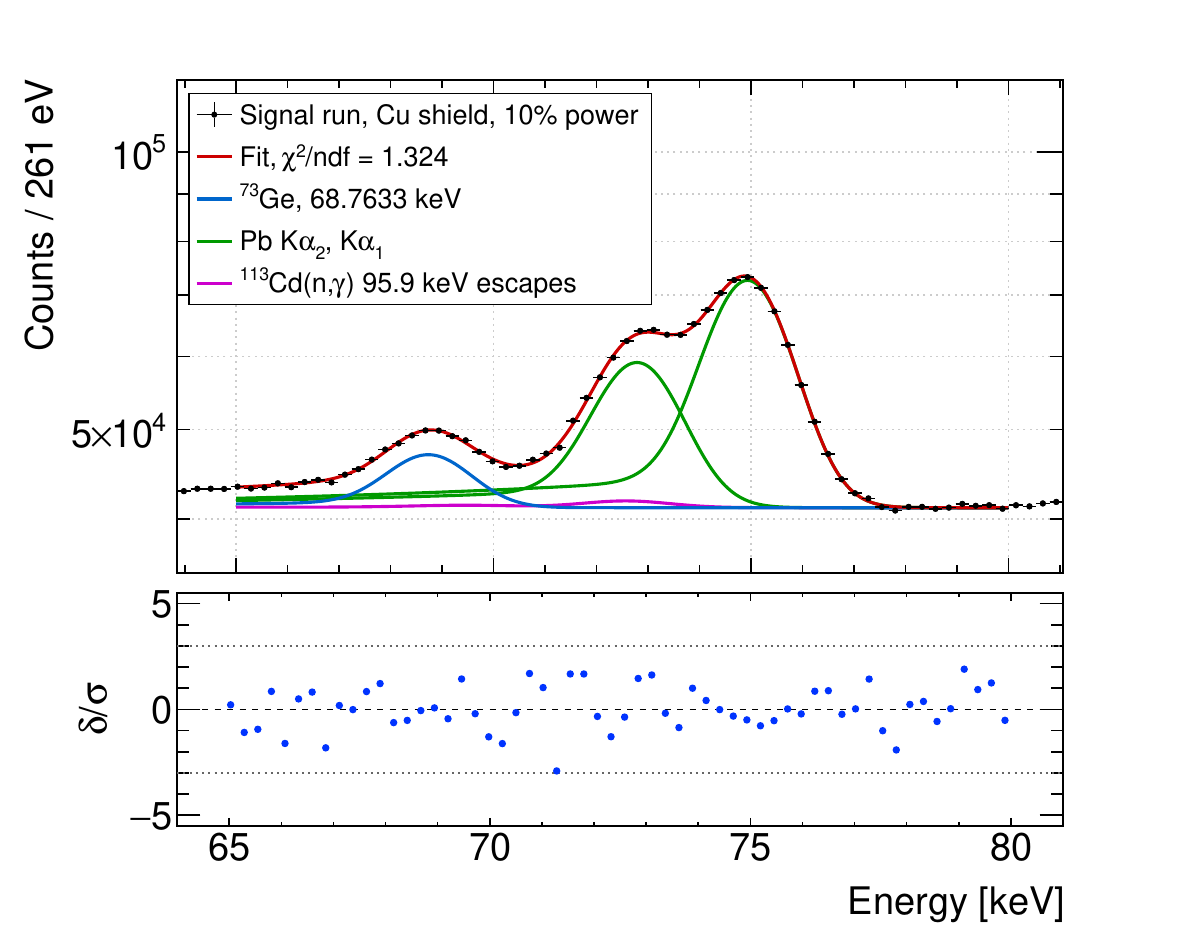}
	\caption{Fit to the calibrated day~1 Cu-shield signal run at 10\% reactor power. The fit is unbinned; the data are shown in bins of the 0.26~keV period of the digitized energies. }
	\label{fig:czt_fit}
\end{figure}

We used two methods to fit the 68.75~keV $\gamma$ ray.
The presence of Pb K$\alpha$ peaks in the data captured on day~1 complicates fitting the 68.75~keV $\gamma$ ray because it lies on the tail of the Pb K$\alpha_2$ peak.
We fit the signal and active background runs simultaneously with unbinned maximum likelihood estimation to a three-peak and two-peak model, respectively, to properly constrain the shape of the Pb peaks and minimize the impact on the extracted Ge peak centroid.
The tail parameters of all three peaks are fit as one free parameter because the charge collection efficiency should be constant over that energy region and interaction position within the detector.
We implemented the fits using the RooFit~\cite{Verkerke2003} library of ROOT~\cite{Brun1997}.
Figure~\ref{fig:czt_fit} shows the resulting fit model for the Cu-shield signal run; the $\chi^2$ value is relative to the binning shown.
\par
\begin{figure}[tbp]
	\centering
	\includegraphics[width=\columnwidth]{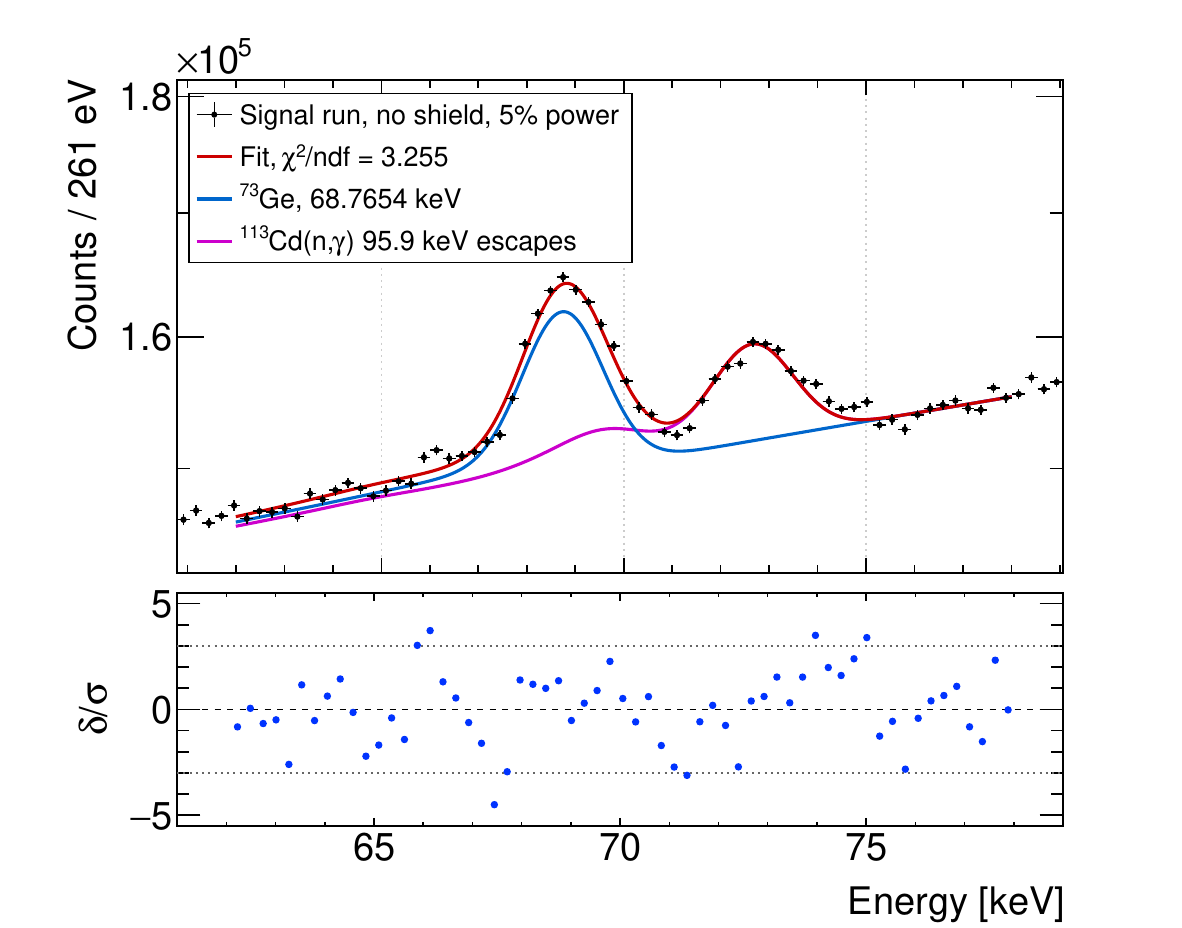}
	\caption{Fit to the calibrated day~2 signal run at 5\% reactor power, without shielding. Binning as in Fig.~\ref{fig:czt_fit}.}
	\label{fig:czt_fit_0115}
\end{figure}

 We also used unbinned maximum likelihood estimation for the data taken on day~2.
In this case, the model consisted only of the Ge peak and the 95.902~keV escape peaks as described in Section~\ref{sec:escapes}.
Figure~\ref{fig:czt_fit_0115} shows the best-fit model.
We used a linear background because the continuum is significantly sloped compared to the data acquired on day~1.
Because the escape-peak fit required a quadratic continuum model, we also performed the fit using a quadratic background and took the 2.2~eV difference in the Ge centroid position as a systematic.
The tail model of the Ge peak could not be linked to nearby peaks as described earlier, so we performed fits with free tail parameters and with the tail values interpolated between the parameters obtained from the \iso{241}{Am} and \iso{133}{Ba} calibration data.
The value reported in Table~\ref{tab:czt_runs} utilizes the tail model formed from the calibration data.
We took the difference in the extracted Ge peak centroid between the two tail models as a systematic.
\par The results are summarized in Table~\ref{tab:czt_runs}.
Each run's systematic uncertainty is the quadrature sum of its contributions to the systematic uncertainties in Table~\ref{tab:czt_budget}.
\begin{table}[tbp]
	\centering
	\caption{Results of the day~1 simultaneous fits of the signal and active background runs and the day~2 fit of the signal run alone. The weight listed is the contribution of each result to the combination of the four CZT results.
	}
	\label{tab:czt_runs}
	\small
	\setlength{\tabcolsep}{3pt}
	\begin{tabular}{@{}lccccccc@{}}
		\toprule
		        &                     &         & \multicolumn{4}{c}{Uncertainty [eV]} &                           \\
		\cmidrule(lr){4-7}
		Shield  & \shortstack{Reactor                                                                              \\\rule{0pt}{2.0ex}power} & \shortstack{\smash[b]{$E_\gamma$}\\\rule{0pt}{2.0ex}[keV]} & Fit & Cal.
		        & Syst.
		        & Total
		        & Weight                                                                                           \\
		\midrule
		\multicolumn{8}{@{}l}{\textit{Day~1}}                                                                      \\
		Cu + Pb & 10\%                & 68.7633 & 20.5                                 & 6.3  & 1.5  & 21.5 & 0.43 \\
		Cd + Pb & 10\%                & 68.7222 & 31.2                                 & 6.4  & 3.1  & 32.0 & 0.19 \\
		Cd + Pb & 25\%                & 68.7335 & 33.2                                 & 18.5 & 6.0  & 38.5 & 0.13 \\
		\midrule
		\multicolumn{8}{@{}l}{\textit{Day~2}}                                                                      \\
		None    & 5\%                 & 68.7654 & 16.7                                 & 6.2  & 21.5 & 27.9 & 0.25 \\
		\bottomrule
	\end{tabular}
\end{table}
\subsection{Combined result}
\label{sec:czt_result}
We combined the results using the best linear unbiased estimate~\cite{Lyons1988,Valassi2003} to account for correlated uncertainties, \textit{e.g.,} the base calibration and transfer method, and the escape-peak intensities.
This procedure yielded a value of
\begin{equation}
	E_\gamma^{\mathrm{CZT}} = 68.7523 \pm 0.0144~\mathrm{keV}.
\end{equation}
The full uncertainty budget is given in Table~\ref{tab:czt_budget}.
\begin{table}[tbp]
	\centering
	\caption{Uncertainty budget of the CZT result}
	\label{tab:czt_budget}
	\small
	\setlength{\tabcolsep}{4pt}
	\begin{tabular}{@{}lc@{}}
		\toprule
		Source                                              & \shortstack{Uncertainty \\\rule{0pt}{2.0ex}[eV]} \\
		\midrule
		Statistical                                         & 12.2                    \\
		Calibration offset                                  & 3.7                     \\
		Calibration gain                                    & 2.7                     \\
		\midrule
		\multicolumn{2}{@{}l}{\textit{Systematic}}                                    \\
		Day~2 tail model                                    & 4.9                     \\
		Day~2 continuum model                               & 0.6                     \\
		Gain transfer                                       & 1.1                     \\
		\iso{113}{Cd}(n,$\gamma$) 95.9~keV escape fractions & 3.3                     \\
		\midrule
		Total                                               & 14.4                    \\
		\bottomrule
	\end{tabular}
\end{table}
\section{Recommended Value}
\label{sec:recommended}
As discussed in Section~\ref{sec:previous}, our recommended value includes only measurements using detectors that do not contain germanium.
While it seems likely that the entire set of Jones and Kraner 1971 measurements is reliable, only the measurements of the $\gamma$ ray produced by the \iso{73}{Ge}(p,p$'\gamma$) reaction are stated to use a Si(Li) detector~\cite{Jones1971}, so only these results are included.
The 1975 measurement by Jones and Kraner, which also used a Si(Li) detector, is included~\cite{Jones1975}.
The three results of Kavner \textit{et al.} are included.
\par Before computing the recommended value, we recalibrate the Jones and Kraner results, which used now out-of-date values for the energy of the \iso{241}{Am} $\gamma$ ray~\cite{Jones1971,Jones1975} and the Pb fluorescence lines~\cite{Bearden1967}.
The new \iso{241}{Am}, Pb K$\alpha_1$, and Pb K$\alpha_2$ reference energies were linearly interpolated against the old values to determine the adjusted calibration.
We then evaluated the calibration function at the previously reported $\gamma$-ray energy to determine the change.
The result is an increase of 2.02~eV.
\par The results of Kavner~\textit{et al.}~\cite{Kavner2026} used the modern value for \iso{241}{Am}, but out-of-date values for Pb X rays~\cite{Bearden1967}.
The corresponding correction is at most $+0.85$~eV, which is an order of magnitude below the stated uncertainties, so we used the results as published.
\begin{table}[tbp]
	\centering
	\caption{Measurements that form the recommended value. The Jones and Kraner values include a $+2.02$~eV adjustment to current reference energies; the Kavner \textit{et al.} values are as published. All results are from \iso{72}{Ge}(n,$\gamma$) except the 1971 value, which is from \iso{73}{Ge}(p,p$'\gamma$).}
	\label{tab:recommended}
	\small
	\setlength{\tabcolsep}{3pt}
	\begin{tabular}{@{}llcc@{}}
		\toprule
		Measurement                 & Detector & $E_\gamma$ [keV]     & Weight \\
		\midrule
		1971 Jones and Kraner       & Si(Li)   & $68.7485 \pm 0.0090$ & 0.17   \\
		1975 Jones and Kraner       & Si(Li)   & $68.7570 \pm 0.0050$ & 0.54   \\
		2025 Kavner \textit{et al.} & CdTe     & $68.7484 \pm 0.0189$ & 0.04   \\
		2025 Kavner \textit{et al.} & Si       & $68.7529 \pm 0.0114$ & 0.10   \\
		2025 Kavner \textit{et al.} & Si       & $68.7555 \pm 0.0128$ & 0.08   \\
		2026 This work              & CZT      & $68.7523 \pm 0.0144$ & 0.07   \\
		\midrule
		Recommended                 &          & $68.7544 \pm 0.0037$ &        \\
		\bottomrule
	\end{tabular}
\end{table}
\par Table~\ref{tab:recommended} lists the six values and their weights.
The error-weighted mean of the six values\footnote{Without the recalibration, $E_\gamma$ would be 68.7530~keV.} is
\begin{equation}
	E_\gamma = 68.7544 \pm 0.0037~\mathrm{keV}.
\end{equation}
\section{Conclusion}
\label{sec:conclusion}
Using a CZT detector, we measured the energy of the 68.75~keV \iso{73}{Ge} $7/2^+ \rightarrow 9/2^+$ $\gamma$ ray to be $E_\gamma^{\mathrm{CZT}} = 68.7523 \pm 0.0144$~keV, and we recommend $E_\gamma = 68.7544 \pm 0.0037$~keV for adoption in the nuclear data.
The recommended value is 2.4~eV higher than the evaluated $68.752 \pm 0.007$~keV~\cite{Singh2019}, with approximately half the uncertainty.
The recent quenching factor measurements~\cite{Collar2021,Kavner2024} are super-Lindhard using any combination of the recoil energies and $\gamma$-ray values shared between Ref.~\cite{Kavner2026} and this work.
Further studies are needed to determine whether remaining systematic effects can account for the discrepancy between these measurements and the apparent agreement of recent CONUS/CONUS+ reactor \cevns{} results with the Lindhard theory~\cite{Ackermann2024,Ackermann2025}.
% will fix vertical spacing issue if still there after word cuts
\begin{acknowledgments}
	This work was supported by the U.S. Department of Energy, Office of Nuclear Energy under DOE Idaho Operations Office Contract DE-AC07-051D14517 as part of a Nuclear Science User Facilities experiment.
	We thank the staff of the Ohio State University Nuclear Reactor Laboratory: Raymond Cao, Kevin Herminghuysen, Andrew Kauffman, Debra Lemak, Maria McGraw, and Susan White for their assistance in coordinating, setting up, and operating the experiment.
	We are grateful to Prof.~Zhong He and H3D for lending us the M400 CZT detector used in this work; we thank Amii Lamm for explaining the associated software.
\end{acknowledgments}
\bibliography{refs.bib}
\end{document}